\pdfoutput=1
\documentclass[conference, 10pt]{IEEEtran}
\IEEEoverridecommandlockouts

\usepackage{color}
\usepackage{theorem}
\usepackage{times,amsmath,epsfig}
\usepackage{amssymb}
\usepackage[caption=false,font=footnotesize]{subfig} 
\usepackage{cite}
\usepackage{url}
\usepackage[capitalise]{cleveref}
\usepackage{tikz, pgfplots}
\usepackage{moresize}
\usepackage{array}
\usepackage{algorithm,algpseudocode}

\input{mysymbol.sty}

\pgfplotsset{compat=1.17}
\pgfplotstableset{col sep=semicolon}
\usepgfplotslibrary{fillbetween}
\tikzset{every mark/.append style={scale=1.5, solid}, font=\small}
\pgfplotsset{
    width=1.05\textwidth,
    height=5.5cm,
    legend style={
        font=\ssmall ,  
        inner xsep=1pt,
        inner ysep=1pt,
        nodes={inner sep=1pt}},
    legend cell align=left,
    every axis/.append style={line width=.5pt},
 	every axis plot/.append style={line width=1.5pt},
 	every axis y label/.append style={yshift=-4pt}
}
\usepgfplotslibrary{external}
\title{Non-negative DAG Learning from Streaming Data}
\author{\IEEEauthorblockN{Samuel Rey}
\IEEEauthorblockA{\textit{Dept. of Signal Theory and Communications} \\
\textit{Rey Juan Carlos University}, Madrid, Spain \\
samuel.rey.escudero@urjc.es}
\and
\IEEEauthorblockN{Madeline Navarro}
\IEEEauthorblockA{\textit{Dept. of Electrical and Computer Engineering} \\
\textit{Northeastern University}, Boston, MA, USA \\
m.navarro@northeastern.edu}
\and[\hfill\mbox{}\par\mbox{}\hfill] 
\IEEEauthorblockN{Gonzalo Mateos}
\IEEEauthorblockA{\textit{Dept. of Electrical and Computer Engineering} \\
\textit{University of Rochester}, Rochester, NY, USA \\
gmateosb@ece.rochester.edu}
\and
\IEEEauthorblockN{Santiago Segarra}
\IEEEauthorblockA{\textit{Dept. of Electrical and Computer Engineering} \\
\textit{Rice University}, Houston, TX, USA \\
segarra@rice.edu
\thanks{{This work was supported in part by the NSF under Awards ECCS 2231036 and CCF 2340481, the Spanish AEI under Grants PID2022-136887NB-I00 and PID2023-149457OB-I00, and by the Community of Madrid (via grants CAM-URJC F1180 (CP2301), TEC-2024/COM-89, and Madrid ELLIS Unit).}}}
}

\begin{document}
%
\maketitle
\begin{abstract}
This paper introduces an online algorithm for learning directed acyclic graphs (DAGs) from streaming observational data. DAG structure identification is central to causal discovery and machine learning, yet the acyclicity constraint is notoriously hard to enforce. While smooth acyclicity functions unlock continuous optimization-based techniques, most existing approaches are batch-oriented and assume a static DAG. Unlike prior work, we consider a streaming setting where observations arrive sequentially and the graph topology may change over time. Under the simplifying assumption of non-negative edge weights, we leverage an exact characterization of acyclicity that leads to a more favorable optimization landscape. We formulate DAG learning as a penalized optimization problem and propose an online projected-gradient descent (PGD) algorithm that performs only a few iterations whenever a new signal is observed. The method updates the adjacency matrix estimate using recursive covariance information, without storing the full history of observations. This design yields computationally efficient iterations that can adapt to distributional shifts or changes in the underlying DAG. We also show that the true DAG is the unique global minimizer of the population Lagrangian and that PGD converges locally to it. Numerical tests on synthetic datasets corroborate the effectiveness and adaptivity of the proposed online algorithm.
\end{abstract}

\section{Introduction}\label{s:introduction}
Directed acyclic graphs (DAGs) are pervasive in fields as diverse as biology, genetics, machine learning, and signal processing~\cite{sachs2005causal,rey2026directed,seifert2023causal}. Crucially, they constitute the backbone of Bayesian networks and causal inference~\cite{koller2009probabilistic,peters2017elements}.
In most practical scenarios, however, the DAG is not known beforehand and must be learned from passive nodal observations, a task referred to as DAG structure learning~\cite{mateos2019connecting,vowels2022d,mateos2026concomitant}. This task is notoriously challenging because acyclicity is a combinatorial constraint, which renders the problem NP-hard in general~\cite{chickering2004large}. Nonetheless, recent advances have led to tractable and effective relaxations. 
Continuous acyclicity functions replace the combinatorial constraint with a smooth characterization, unlocking gradient-based optimizers~\cite{zheng2018dags,wei2020dags,ng2020role,bello2022dagma,saboksayr2023colide}. Alternatively, order-based methods first sort the nodes topologically and then estimate the edges compatible with said ordering~\cite{reisach2021beware,rolland2022score,deng2023optimizing}.

In this context, research efforts have largely focused on either devising alternative means to enforce acyclicity~\cite{yu2019dag,bello2022dagma,ng2022convergence} or designing score functions tailored to different data models~\cite{ng2020role,saboksayr2023colide,misiakos2023learning}.
Despite substantial progress in this space, most existing methods \emph{learn a static DAG in a batch setting}, where all the observations are stored and processed jointly.
In practice, however, data often arrive sequentially, and solving a batch problem from scratch for every new datum is computationally prohibitive. Moreover, the DAG itself may vary over time as in gene regulation, brain connectivity, or financial markets~\cite{song2009time,chan2023moving,giannakis18}, and envisioned \emph{online estimators} must track these changes. This dynamic variant differs from that of learning (typically static) DAGs from multivariate time series~\cite{pamfil2020dynotears}, which accounts for lagged temporal dependencies in the signals and is often performed in a batch setting. 

In the broader context of graph learning, the online setting has been extensively studied, and several algorithms are available to efficiently track time-varying graphs from streaming signals~\cite{mateos2019connecting,giannakis18,shafipour2020online,natali2022learning,money2023scalable,buciulea2025online}.
For DAGs, however, online methods are scarce. The closest works arise in causal discovery with interventions, where a \emph{static DAG} is learned at low complexity~\cite{peng2025causal}, or, sequentially as interventions are applied~\cite{butler2025online}. 
Hence, learning time-varying DAGs from streaming data remains largely unexplored. A key obstacle is that existing acyclicity functions lead to challenging non-convex landscapes, and the resulting solvers rely on nested loops and hyperparameter schedules; e.g., the augmented Lagrangian in~\cite{zheng2018dags} or the central path method in~\cite{bello2022dagma,saboksayr2023colide}.
Accordingly, such schemes are at odds with the limited computational budget available per observation in a streaming setting.

To bridge this gap, we propose an online method to \emph{learn time-varying, non-negative  DAGs from streaming observational data}. 
Although admittedly restrictive, the assumption of non-negative edge weights is natural in systems devoid of inhibitory effects, such as excitatory neuronal networks, flow and contagion models, or DAGs with binary edges~\cite{mateos2026concomitant}. Non-negativity leads to a simpler acyclicity characterization~\cite{rey2026exploiting,navarro2026nonnegative}, which we leverage to formulate a \emph{relaxed} DAG learning problem that promotes acyclicity through a penalty rather than imposing it as a hard constraint. The benign structure of this formulation circumvents costly nested loops and hyperparameter schedules, and paves the way for an online algorithm based on projected gradient descent (PGD). Whenever a new signal is observed, we update a recursive estimate of the data covariance matrix and perform a few PGD iterations to refine the DAG adjacency matrix, thus remaining computationally efficient and adapting to changes in the graph. In the population regime, we show the true DAG is the unique global minimizer of the relaxed problem and that PGD is locally convergent to this desired solution. We assess the performance of our online method through numerical experiments with simulated stationary and time-varying DAGs.

\section{Fundamentals of DAG learning}
\label{s:fundamentals}

This section introduces the notation and fundamental graph-theoretic concepts related to DAGs, and reviews the continuous formulation of the DAG structure learning problem.

Let $\ccalD=(\ccalV,\ccalE)$ be a DAG with node set $\ccalV=\{1,\ldots,N\}$ and directed edge set $\ccalE\subseteq \ccalV\times\ccalV$, where an edge $(i,j)\in\ccalE$ represents a directed link from node $i$ to node $j$. 
The topology of $\ccalD$ is encoded by a weighted adjacency matrix $\bbW\in\reals^{N\times N}$, where $W_{ij}\neq 0$ if and only if $(i,j)\in\ccalE$. 
A graph signal supported on $\ccalD$ is represented by a vector $\bbx\in\reals^N$, where the $i$-th entry $x_i$ denotes the signal value associated with node $i$.

The goal of DAG structure learning is to infer the connectivity encoded in $\bbW$ from nodal observations.
Let $\bbX := [\bbx_1,\ldots,\bbx_M]\in\reals^{N\times M}$ collect $M$ observed graph signals. 
We assume that these observations follow a linear structural equation model (SEM) of the form
\begin{equation}
    \bbX = \bbW^\top \bbX + \bbZ,
    \label{eq:sem}
\end{equation}
where $\bbZ\in\reals^{N\times M}$ contains the exogenous noise.
Its columns are assumed to be independent and identically distributed zero-mean random vectors with mutually independent entries and covariance matrix $\bbSigma_{\bbz}=\sigma^2\bbI$.
Mutual independence of the exogenous noise variables is a standard requirement for causal interpretation and identifiability in SEMs~\cite{loh2014high}, \cite[pp. 83--84]{peters2017elements}.

Denote by $\mbD$ the set of weighted adjacency matrices whose support corresponds to a DAG.  A central challenge in DAG learning comes from the combinatorial acyclicity constraint $\bbW\in\mbD$. 
A prominent line of work relaxes the discrete DAG constraint with a smooth function $h:\reals^{N\times N}\to\reals$ satisfying $h(\bbW)=0 \Leftrightarrow \bbW \in \mbD$~\cite{zheng2018dags}.
This way, DAG structure learning can be cast as the non-convex, continuous optimization problem
\begin{equation}
    \min_{\bbW} \;
    F(\bbW;\bbX)
    \quad
    \mathrm{s. to}
    \quad
    h(\bbW)=0,
    \label{eq:dag_learning}
\end{equation}
where $F(\bbW;\bbX)$ is a data-dependent score function that measures how well $\bbW$ explains the observations. When $\bbX$ follows the linear SEM in \eqref{eq:sem}, a common choice is $F(\bbW;\bbX) = \frac{1}{2M} \| \bbX - \bbW^\top \bbX \|_F^2 + \alpha \| \bbW \|_1$, which balances a least-squares (LS) data-fidelity term with an $\ell_1$-norm regularizer to promote sparsity. The trade-off is controlled by tuning $\alpha\in\reals_+$.

The formulation in \eqref{eq:dag_learning} was pioneered by NOTEARS~\cite{zheng2018dags}, and subsequent work in 
DAGMA~\cite{bello2022dagma} puts forth
\begin{equation}
    h_{\mathrm{dagma}}^S(\bbW) 
    = 
    N\log(S) 
    - 
    \log\det\left(S\bbI-\bbW\circ\bbW\right),
    \label{eq:dagma}
\end{equation}
with $S \in \reals_+$ and $\circ$ denoting the Hadamard product.
The log-determinant characterization provides a numerically attractive acyclicity surrogate and has been shown to perform favorably.

Despite enabling the use of continuous optimization techniques, these approaches present two main limitations.
First, most square the adjacency entries via $\bbW\circ\bbW$, which leads to complex non-convex optimization landscapes. It also nulls the gradient of $h$ at every DAG, so the first-order optimality conditions of \eqref{eq:dag_learning} become degenerate~\cite{wei2020dags,rey2026exploiting}.
Second, they typically assume a static DAG, falling short in dynamic environments. Next, we address both limitations by focusing on time-varying DAGs with non-negative edge weights.

\section{Learning non-negative time-varying DAGs}\label{s:tv_dag_learning}
We consider a time-varying setting, where 
$\ccalD_t=(\ccalV,\ccalE_t)$ denotes the DAG at time $t$. We assume that the node set $\ccalV$ remains fixed, while the edges in $\ccalE_t$ can vary. Let $\bbW_t\in\reals^{N\times N}$ be the associated weighted adjacency matrix.
The $M$ observations available at time $t$ are collected in $\bbX_t\in\reals^{N\times M}$ and adhere to the linear SEM in \eqref{eq:sem}, where $\bbW_t$ replaces $\bbW$.

We assume that the edge weights are non-negative, which enables a simpler characterization of acyclicity. Specifically, we adopt the smooth function introduced in NOMAD~\cite{rey2026exploiting}
\begin{equation}
    h_+(\bbW) := - \log\det(\bbI - \bbW).
    \label{eq:nonnegative_acyclicity}
\end{equation}
For any non-negative matrix $\bbW\in\reals_+^{N\times N}$ with spectral radius $\rho(\bbW)<1$, this function is well defined and satisfies $h_+(\bbW)=0 \Leftrightarrow \bbW \in \mbD$. 
Note that $h_+$ is a simplified version of the DAGMA function in \eqref{eq:dagma}, with $S=1$ and devoid of the Hadamard product. As a result, its gradient does not vanish at DAGs, so the optimality conditions are no longer degenerate, and the resulting optimization landscape is more benign~\cite{rey2026exploiting}. 


\subsection{Batch estimator}
We thus propose to estimate the time-varying DAG $\bbW_t$ from the observations $\bbX_t$ via the batch formulation
\begin{alignat}{2}\label{eq:batch_problem}
    \min_{\bbW} \quad 
    & \frac{1}{2}\tr\left( (\bbI-\bbW)^\top \hbC_t (\bbI-\bbW) \right) 
    + \alpha \!\sum_{i,j=1}^N\! W_{ij}
    + \lambda h_+(\bbW)
    \nonumber \\
    \mathrm{s. to}\quad
    & \bbW \geq 0, \;\; \rho(\bbW) < 1.
\end{alignat}
Here, the first two terms constitute the score function, denoted as $F(\bbW;\hbC_t)$ with a slight abuse of notation. The LS criterion is rewritten using the sample covariance matrix $\hbC_t = \frac{1}{M}\bbX_t\bbX_t^\top$, and the $\ell_1$ norm reduces to a linear term due to the non-negativity of $\bbW$.
As for the feasible set, it enforces the non-negativity of $\bbW$ and bounds its spectral radius, which ensures that $h_+$ is well-defined and remains a valid acyclicity function.
Crucially, we relax the equality constraint in \eqref{eq:dag_learning} and instead promote acyclicity through the regularizer $h_+(\bbW)$, weighted by $\lambda\in\reals_+$.
Hence, the objective of \eqref{eq:batch_problem} can be viewed as the Lagrangian function with fixed multiplier $\lambda$.

Although the batch estimator in \eqref{eq:batch_problem} presupposes that all signals are jointly available, it can be adapted to an online setting where data arrive sequentially in time. To this end, first notice that $\bbX_t$ enters only through the sample covariance matrix $\hbC_t$, which can be updated recursively to avoid storing the entire data matrix and thus reduce the memory footprint. Second, relaxing the acyclicity constraint with a fixed $\lambda$ enables the use of single-loop iterative algorithms. Nevertheless, the problem remains non-convex due to $h_+$, and it is unclear whether a regularizer with a fixed, finite $\lambda$ can enforce acyclicity exactly.

To shed light on this issue and motivate the proposed formulation, we analyze it in the \emph{population} regime as $M\to\infty$.
In this case, the sample covariance in \eqref{eq:batch_problem} is replaced by $\bbC_t$, and the sparsity penalty is no longer needed (i.e., $\alpha=0$), which gives rise to the population Lagrangian function
\begin{equation}
    \bar{L}_t(\bbW,\lambda) := \frac{1}{2}\tr\left( (\bbI-\bbW)^\top \bbC_t (\bbI-\bbW) \right) + \lambda h_+(\bbW).
    \label{eq:pop_lagrangian}
\end{equation}
Although the DAG (and hence $\bbC_t$) may change with $t$, $\bbC_t$ is exactly known at every time instant. Consider the set $\bar{\ccalW}:=\{\bbW\geq 0 : \rho(\bbW)\leq\bar{\rho},\, \|\bbW\|_2\leq\kappa\}$, with $\bar{\rho}\in(0,1)$ and $\kappa\geq\|\bbW_t\|_2$, which is a compact subset of the feasible set of \eqref{eq:batch_problem}. The DAG adjacency matrix 
$\bbW_t$ is then estimated by minimizing
\begin{equation}
    \min_{\bbW\in\bar{\ccalW}} \; \bar{L}_t(\bbW,\lambda),
    \label{eq:pop_problem_alt}
\end{equation}
which we solve by running PGD until convergence. This entails the iterates
\begin{equation}
    \bbW^{(k+1)} = \Pi_{\bar{\ccalW}} \big( \bbW^{(k)} - \eta \nabla \bar{L}_t(\bbW^{(k)},\lambda) \big),
    \label{eq:pop_pgd}
\end{equation}
where $\eta>0$ is the stepsize and $\Pi_{\bar{\ccalW}}$ denotes the projection onto $\bar{\ccalW}$.
Then, the following result characterizes the global minimizer of \eqref{eq:pop_problem_alt} and establishes the local convergence of \eqref{eq:pop_pgd}.

\begin{theorem}\label{th:main_result}
Let the observations adhere to the linear SEM in \eqref{eq:sem} with non-negative DAG $\bbW_t$ and unit noise variance, i.e., $\sigma^2=1$.
Then, for every $\lambda\geq 1$, the following statements hold.

\noindent\textup{(i)} $\bbW_t$ is the unique global minimizer of \eqref{eq:pop_problem_alt}.

\noindent\textup{(ii)} There exists $\epsilon>0$ such that the iterates in \eqref{eq:pop_pgd}, run with a sufficiently small stepsize, converge to $\bbW_t$ if $\|\bbW^{(k)}-\bbW_t\|_F<\epsilon$ for some $k$.
\end{theorem}

The proofs of \textup{(i)} and \textup{(ii)} are analogous to those of~\cite[Th.~1 and Th.~4]{rey2026exploiting}, respectively. The main idea behind \textup{(i)} is that, for $\lambda\geq 1$, $\bar{L}_t(\bbW,\lambda)$ is lower-bounded by a convex function of $h_+(\bbW)$ whose minimum is attained only at $h_+(\bbW)=0$ and equals $\bar{L}_t(\bbW_t,\lambda)$.
Hence, every global minimizer is a DAG, and the identifiability of linear SEMs with equal noise variances~\cite{loh2014high} ensures that it coincides with $\bbW_t$. Theorem~\ref{th:main_result} asserts that, in the population regime, relaxing the acyclicity constraint incurs no loss, since the true DAG remains the unique solution for a fixed and finite $\lambda$. Moreover, PGD converges to $\bbW_t$ when initialized sufficiently close. This suggests that neither multiplier updates nor penalty schedules are needed, paving the way for the single-loop online algorithm presented next.
Because \textup{(ii)} considers PGD iterations for fixed $t$ and a projection onto $\bar{\ccalW}$ [cf. \eqref{eq:projection_step}], convergence guarantees for the online scheme are left as future work.

\subsection{Online learning from streaming data}
Departing from the classical batch formulation, we now consider the online setting whereby a single graph signal $\bbx_t\in\reals^N$ arrives at each time instant $t=1,2,\ldots$.
In this streaming context, solving \eqref{eq:batch_problem} to high accuracy for every data acquisition instant incurs a prohibitive computational burden, especially in delay-sensitive applications. Therefore, we develop \emph{OnNOMAD}, an online counterpart of NOMAD~\cite{rey2025nonnegative,rey2026exploiting} with a fixed multiplier. Upon acquiring a new datum $\bbx_t$, our idea is to update the covariance matrix and then refine the estimate of the (possibly time-varying) DAG $\bbW_t$ via a few PGD iterations, as detailed next and summarized in Algorithm~\ref{alg:online_pgd}.

\begin{algorithm}[t]
\caption{OnNOMAD: online DAG learning via PGD}
\label{alg:online_pgd}

\begin{algorithmic}[1]
\Require $\hat{C}_0 \succeq 0$, $\eta, \alpha, \lambda > 0$, $\gamma \in (0, 1)$
\State Initialize $\hbW_0 = \bbzero$ and $t=1$
\While{a new signal $\bbx_t$ is observed}
    \State Update covariance $\hbC_t$ according to \eqref{eq:cov_update} 
    \State Perform gradient step as in \eqref{eq:gradient_step}  
    \State Project onto the non-negative orthant as in \eqref{eq:projection_step}
    \State $t = t + 1$
\EndWhile
\State \Return sequence $\{ \hbW_t \}$
\end{algorithmic}
\end{algorithm}

\vspace{1mm}
\noindent\textbf{Step 1 -- Covariance update.} Since a single signal $\bbx_t$ is observed at each time instant $t$, the sample covariance in \eqref{eq:batch_problem} is replaced by a recursive estimate~\cite{natali2022learning}, still denoted by $\hbC_t$.
For a forgetting factor $\gamma\in(0,1)$, this estimate is updated as
\begin{equation}
    \hbC_t = \gamma \hbC_{t-1} + (1-\gamma)\bbx_t\bbx_t^\top.
    \label{eq:cov_update}
\end{equation}
The exponentially-weighted update gradually forgets past observations, so it is tailored to non-stationary scenarios where the underlying DAG or the signal distribution vary over time.
In contrast, when the DAG remains static (i.e., the data are stationary), we resort to the standard (infinite-memory) recursive update
\begin{equation}
    \hbC_t = \frac{1}{t}\left((t-1)\hbC_{t-1} + \bbx_t\bbx_t^\top\right),
    \label{eq:cov_update_stationary}
\end{equation}
which assigns the same weight to all the observed signals.

\begin{figure*}[t]
    \centering
    \subfloat[Stationary DAG\label{fig:exp_stationary}]{%
        \includegraphics[width=0.32\textwidth]{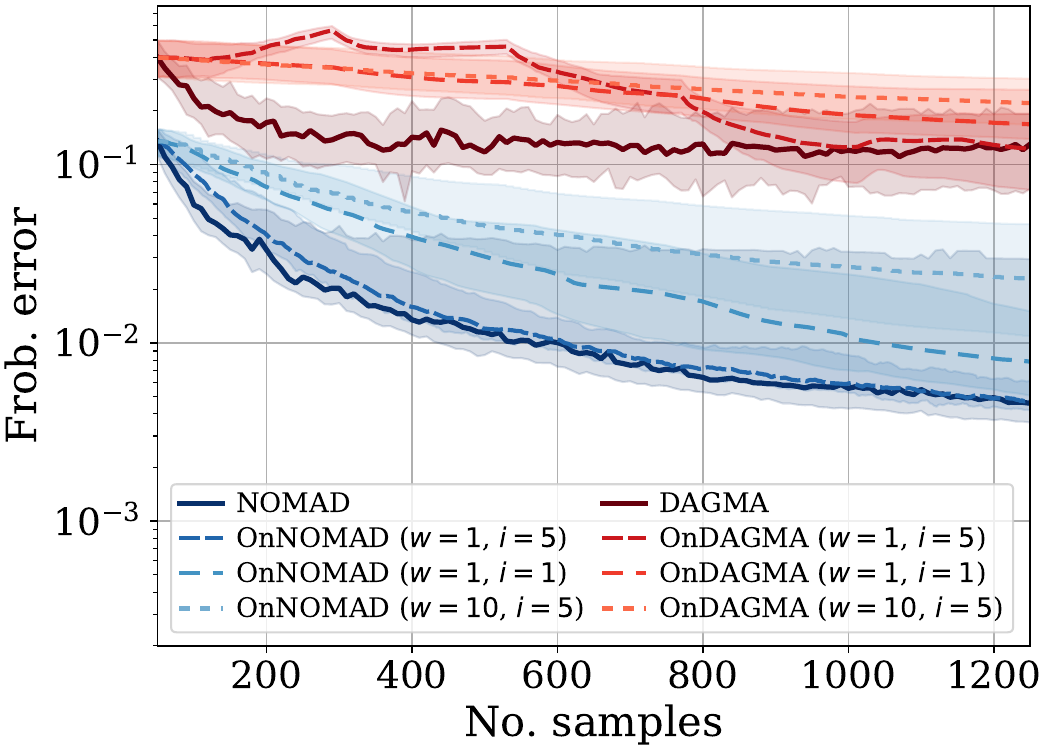}}
    \hfill
    \subfloat[Abrupt changes\label{fig:exp_abrupt}]{%
        \includegraphics[width=0.32\textwidth]{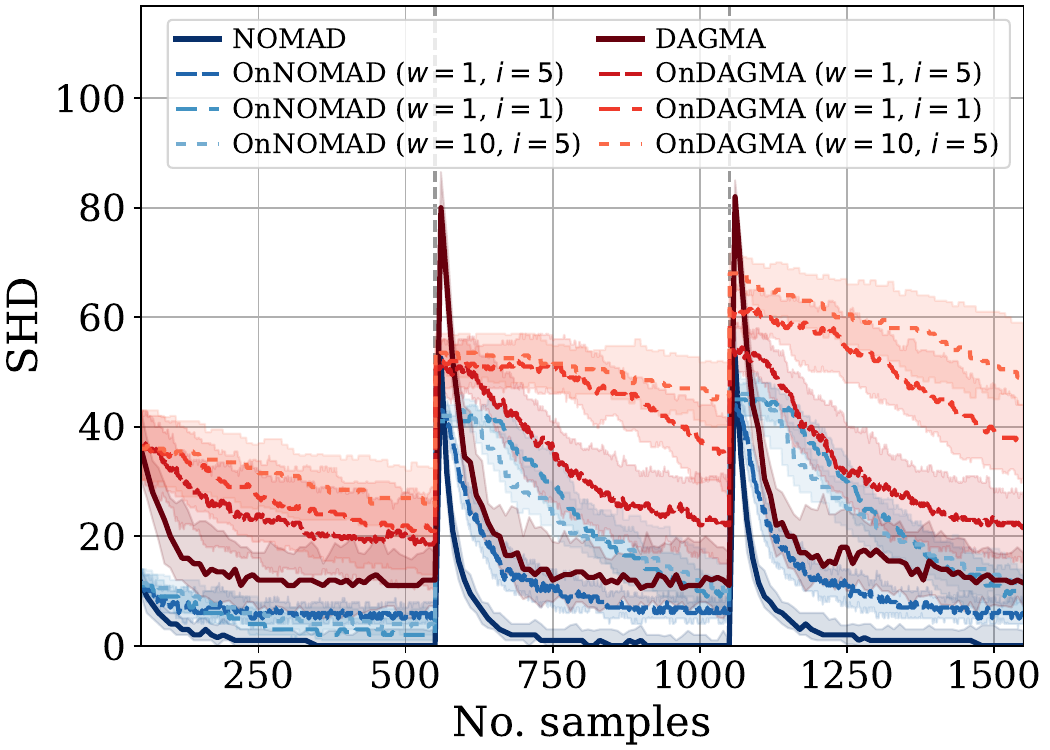}}
    \hfill
    \subfloat[Smooth changes\label{fig:exp_smooth}]{%
        \includegraphics[width=0.32\textwidth]{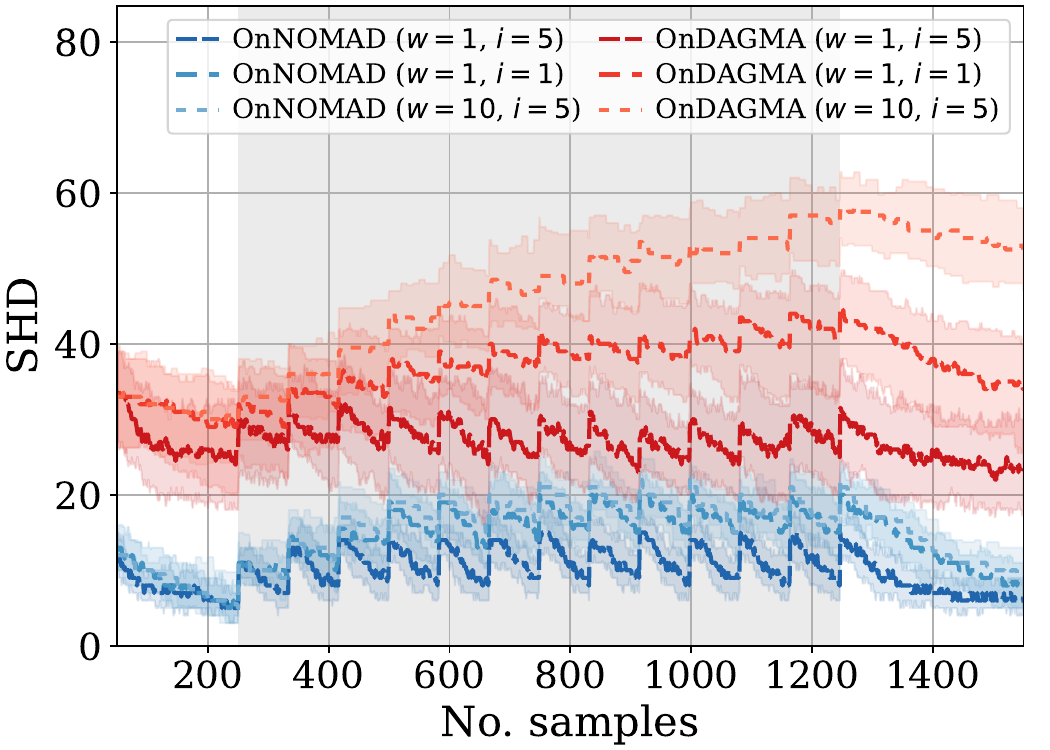}}
    \caption{Numerical evaluation of the online and batch DAG-learning methods as the number of observed signals increases. Lines and bands represent the median and interquartile range over 50 realizations. Online methods are labeled by $(w,i)$, with the estimate being updated every $w$ signals using $i$ iterations. (a) Normalized squared Frobenius error for a stationary DAG. (b) Structural Hamming distance (SHD) for a DAG where 20 edges are rewired at the instants marked by the dashed lines. (c) SHD for a DAG where 3 edges are rewired every 83 signals within the gray interval.}
    \label{fig:experiments}
\end{figure*}

\vspace{1mm}
\noindent\textbf{Step 2 -- Gradient step.} Starting from the previous estimate $\hbW_{t-1}$, we perform a gradient descent step on the objective of \eqref{eq:batch_problem}, namely
\begin{equation}\label{eq:gradient_step}
    \tbW_t \! = \! \hbW_{t-1} \!-\! \eta \left( \nabla F(\hbW_{t-1}; \hbC_t) + \lambda \nabla h_+(\hbW_{t-1}) \right),
\end{equation}
where $\eta>0$ is the stepsize and $F$ is the score function.
With $\bbone$ being the all-ones vector, the gradients in \eqref{eq:gradient_step} are given by
%
\begin{equation*}
    \nabla F(\bbW;\hbC_t) \!=\! \hbC_t(\bbW\!-\!\bbI) \!+\! \alpha \bbone\bbone^\top\!, \;\;
    \nabla h_+(\bbW) \!=\! (\bbI\!-\!\bbW)^{-\top}\!.
\end{equation*}
%

\vspace{1mm}
\noindent\textbf{Step 3 -- Projection.} The new estimate is obtained by projecting $\tbW_t$ onto the non-negative orthant as
\begin{equation}\label{eq:projection_step}
    \hbW_t = \Pi_+ ( \tbW_t ) := \max ( \tbW_t, \bbzero ),
\end{equation}
where the maximum is applied entrywise.
Note that this step only enforces the non-negativity constraint.
The spectral-radius constraint is instead treated as a domain restriction of $h_+$.
We initialize the algorithm at a feasible point, such as $\hbW_0=\bbzero$, and select a stepsize $\eta$ small enough so that the iterates never violate this restriction.

The three steps above are repeated whenever a new signal arrives. 
Although Algorithm~\ref{alg:online_pgd} performs a single PGD iteration per signal, Steps 2 and 3 can be repeated several times if additional computation is available and the extra delay is tolerated.  Moreover, as an alternative to the all-zero initialization, OnNOMAD admits a warm start: one may first collect a small buffer of observations, solve \eqref{eq:batch_problem} approximately, and use the resulting estimate as $\hbW_0$.
Furthermore, since the convergence of PGD can be slow, it can be accelerated in practice by replacing the gradient step in \eqref{eq:gradient_step} with an Adam update~\cite{kingma2015adam}.
Finally, regarding the computational complexity, the cost per iteration is dominated by the inverse $(\bbI-\hbW_{t-1})^{-\top}$ and the matrix products in the gradient of $F$, which incurs $\ccalO(N^3)$ operations.
This cost is reasonable for moderate-size graphs, given that the number of optimization variables is $N^2$, and can be alleviated for larger graphs by resorting to randomized linear-algebra techniques~\cite{mahoney2011randomized}.
As for the memory requirements, only $\hbC_t$ and $\hbW_t$ need to be stored, which amounts to $\ccalO(N^2)$ irrespective of the number of observed signals.

\section{Numerical evaluation}\label{s:experiments}
We now assess the performance of OnNOMAD using synthetic data, considering both stationary and time-varying regimes. All implementation details are available on GitHub\footnote{\url{https://github.com/reysam93/online_dag_learning}}.

Unless otherwise stated, we consider Erd\H{o}s--R\'enyi DAGs with $N=20$ nodes, an average degree of 4, and edge weights drawn uniformly from $[0.5,1]$. Signals are generated from the linear SEM in \eqref{eq:sem} with standard Gaussian noise.
We compare OnNOMAD with OnDAGMA, an online version of DAGMA~\cite{bello2022dagma} that we implement analogously to Algorithm~\ref{alg:online_pgd}. As batch baselines, we consider NOMAD and DAGMA. At each time $t$, they are run until convergence using all the signals generated by the current DAG. For the online methods, we test several configurations where the estimate is updated every $w$ signals using $i$ iterations. They are both initialized with the batch solution obtained from the first 50 signals. As metrics, we use the normalized squared Frobenius error $\|\hbW_t-\bbW_t\|_F^2/\|\bbW_t\|_F^2$ and the structural Hamming distance (SHD) after thresholding $\hbW_t$ at 0.3.
Each curve in Fig.~\ref{fig:experiments} depicts the median and interquartile range over 50 realizations.

\vspace{1mm}
\noindent\textbf{Test case 1 -- Stationary DAG.} Our first experiment considers a streaming scenario where the DAG remains static, and hence the covariance is updated via \eqref{eq:cov_update_stationary}.
To assess how the estimates evolve as new data arrive, Fig.~\ref{fig:exp_stationary} reports the normalized Frobenius error as the number of observed signals increases.
The errors of DAGMA and its online variant eventually plateau despite the availability of additional signals. In contrast, the NOMAD-based methods consistently attain the lowest estimation error, which steadily decreases as more signals are observed. Such behavior is consistent with the benign landscape induced by $h_+$ and it aligns with the population result in Theorem~\ref{th:main_result}.
Notably, every configuration of OnNOMAD outperforms even DAGMA, highlighting the benefit of the simpler acyclicity characterization.
Finally, note that performing only $i=5$ iterations per signal suffices for OnNOMAD to match the performance of NOMAD.

\vspace{1mm}
\noindent\textbf{Test case 2 -- Abrupt changes.} Next, we study the ability of the different methods to adapt to sudden variations in the topology.
To that end, we consider a dynamic DAG where 20 edges are rewired at each of the instants $t_1=550$ and $t_2=1050$.
The online methods now rely on the update in \eqref{eq:cov_update}.
In contrast, the batch methods know $t_1$ and $t_2$ and discard the previous signals at these instants.
Fig.~\ref{fig:exp_abrupt} depicts the SHD versus the number of observed signals. As expected, the SHD spikes whenever the DAG changes, but all the algorithms progressively adapt to the new topology. The batch methods recover faster since they are run until convergence and know $t_1$ and $t_2$.
Once again, the NOMAD-based schemes consistently improve upon DAGMA, and OnNOMAD remains much closer to its batch counterpart than OnDAGMA. This illustrates how the simpler acyclicity function enabled by non-negativity results in a more amenable optimization landscape.

\vspace{1mm}
\noindent\textbf{Test case 3 -- Smooth changes.} We conclude the numerical evaluation with a DAG that undergoes more frequent but smaller changes, where only 3 edges are rewired every 83 signals within the shaded interval in Fig.~\ref{fig:exp_smooth}, which depicts the SHD of the online methods.
We observe that, when the number of iterations per signal is small, the online algorithms do not have enough time to recover between consecutive changes and the error accumulates, whereas it remains stable for $(w,i)=(1,5)$.
Nevertheless, OnNOMAD outperforms OnDAGMA across all the configurations.
More importantly, it accumulates less error with fewer iterations per signal, evidencing a higher resilience to swift topology variations.

\section{Conclusions}\label{s:conclusions}
This paper proposed an online method to learn time-varying DAGs with non-negative edge weights from streaming data.
The non-negativity assumption enabled a simpler acyclicity function, which we leveraged to formulate a relaxed problem where acyclicity is promoted through a penalty rather than imposed as a hard constraint. This formulation gave rise to OnNOMAD, an efficient single-loop algorithm that updates a recursive estimate of the covariance and performs a few PGD iterations whenever a new signal is observed. Our analysis of the relaxed problem in the population regime showed that the true DAG is the unique global minimizer for a fixed and finite penalty weight. Moreover, PGD converges to it when initialized sufficiently close.
Experiments on synthetic data with static and time-varying DAGs showed that OnNOMAD consistently outperforms an online version of DAGMA.

\bibliographystyle{IEEEbib}
\bibliography{myIEEEabrv,biblio}

\end{document}